# Denoising Strategies for Acousto-Electric Imaging: Benchmarking Statistical Model and Deep Learning Methods

Baiqian QI[1], Jiajing ZHANG[1], Yicheng CHENG[1], Wei Yi OON[1], and Wei-Ning LEE[1,2]

1. Department of Electrical and Computer Engineering, Faculty of Engineering, The University of Hong Kong, Hong Kong, China
2. School of Biomedical Engineering, The University of Hong Kong, Hong Kong, China (email: wnlee@hku.hk)

## Abstract

Acoustoelectric (AE) imaging localizes electrical activity through ultrasound-induced modulation of tissue conductivity, but the weak AE effect produces signals with a low signal-to-noise ratio (SNR). Temporal averaging reduces noise but requires repeated measurements, which can limit assessment of transient electrical activity. This study compared inverse filtering, Wiener filtering and singular value decomposition with five neural network architectures: a dense neural network, a one-dimensional convolutional neural network, U-Net, residual U-Net (Res U-Net) and a one-dimensional vision transformer. Spatial and temporal AE acquisitions from *ex vivo* bovine muscle specimens covered different electrical and acoustic excitation settings and input repetition numbers. Twenty specimens were used for the primary benchmark and three additional specimens for generalization tests. System noise was approximately Gaussian across the tested conditions. In spatial reconstruction, Res U-Net achieved the highest mean peak-based SNR (42.16 dB), exceeding simple averaging by 27.52 dB. In temporal evaluation, U-Net achieved the highest mean modified normalized cross-correlation (mNCC) with inputs grouped between acquisitions (0.1474) or within an acquisition (0.1394). U-Net also reconstructed the target at a shallower focal depth and recovered the prominent transient peak in an injected human electroencephalographic waveform, although mNCC was lower than for sinusoidal waveforms. Performance with coded excitation depended on processing order. These results support further evaluation of U-Net and Res U-Net for AE signal restoration, while highlighting dependence on acquisition conditions and the reconstruction objective.

Index terms: Acoustoelectric (AE) effect, Deep learning, Denoising, Muscle, Ultrasound, U-Net

## 1. Introduction

Bioelectric current dynamics underlie fundamental physiological processes, ranging from muscle contraction and cardiac pacing to neurocognitive processing. To map these local current density distributions, Acoustoelectric Imaging (AEI) has emerged as a powerful technique by leveraging the acoustoelectric (AE) effect [1]. This effect arises from the localized modulation of electrical conductivity by ultrasound, which alters local current pathways to generate an AE voltage signal at the ultrasound frequency, proportional to the underlying current density [1]. When applied to the central nervous system, Acoustoelectric Brain Imaging (ABI) enables non-invasive, millimeter-resolution mapping of neural electrophysiology [2]. Recent studies have demonstrated the feasibility of ABI for mapping seizure activity [3] and classifying categorical neural responses [4]. By exploiting localized electrical conductivity modulation, ABI overcomes the spatial blurring and volume conduction artifacts inherent to conventional electroencephalography (EEG) [5] while providing real-time temporal fidelity unmatched by functional magnetic resonance imaging (fMRI) [6]. Despite these advantages, the clinical translation of ABI is fundamentally hindered by its intrinsically low signal-to-noise ratio (SNR). This low SNR is rooted in the exceptionally small acoustoelectric (AE) coupling coefficient—on the order of $10^{-9}\ \mathrm{Pa}^{-1}$ [7]— which yields extremely weak AE signals. Consequently, under safe diagnostic ultrasound pressures ($MI \leq 1.9$ by the FDA guidelines) and physiological current densities ($< 10 - 500\ \mu A\ cm^{-2}$ in the cortex and deeper layers)[8], these AE signals remain deeply buried within instrumental and ambient noise. The literature reports a noise floor equivalent to current density of $1.3\ mA \cdot cm^{-2} \cdot MPa^{-1}$ without the skull and $1.8\ mA \cdot cm^{-2} \cdot MPa^{-1}$ with the skull [9], and these values are orders of magnitude higher than the AE signals associated with the target physiological currents.

For noise reduction in AE signals, temporal averaging is a direct and conventional method. Early studies show that up to 1,000 averages were required to resolve the AE signal of 12mA current against background noise in saline solutions [7, 10]. Some research groups leveraged external pacing stimuli [11] or intrinsic electrocardiogram (ECG) periodicities [12] to achieve high numbers of averaging in cardiac applications. This approach is not favored for mapping neural dynamics because neural currents are significantly weaker than cardiac action potentials and lack deterministic, repeating temporal features [13]. Consequently, current ABI configurations must either inject artificial currents via deep-brain electrodes [3, 14] or evoke repetitive steady-state sensory responses using external flashing visual stimuli [15, 16] for simple averaging. This reliance on repetitive measurement compromises the real-time capacity of ultrasound sensing, rendering ABI blind to transient, non-periodic, and non-reproducible physiological events, such as isolated dendritic spikes [17] or rapid seizure onset zones [18]. Accordingly, achieving robust SNR enhancement without ensemble averaging represents a critical paradigm shift required to unlock ABI’s clinical utility.

The SNR enhancement can be pursued through both hardware- and software-based strategies. While hardware and transducer optimizations can lower baseline noise, existing instrumentation still lacks the sensitivity required to bypass the ensemble averaging process. Algorithmic software post-processing provides a highly flexible, cost-effective, and computationally efficient tool to work in tandem with hardware improvements, synergistically elevating overall imaging performance. Physics-based approaches, such as coded excitation, can enhance SNR without direct hardware modifications, but most of them still require averaging to achieve sufficient noise reduction [19, 20]. Although Hadamard-encoded synthetic beamforming recently enabled real-time acoustoelectric recording, further signal enhancement remains essential to overcome the severe attenuation and phase aberration inherent to transcranial imaging [21]. Beyond traditional frequency-domain bandpass filtering, classical model-based frameworks, including inverse filtering [22], adaptive 2D spatial Wiener filtering [3], matched filtering [23], regularized inversion [24], and an adaptive decoding algorithm based on Fourier fitting [15], have been explored. For instance, a 2D adaptive spatial Wiener filter (WF) paired with Singular Value Decomposition (SVD) achieved a maximum of 16.9 dB SNR improvement, enabling the detection of physiological-level $28\ \mu\text{A}$ currents through a human skull model [3]. However, such spatial linear inverse solvers require 2D image data and remain fundamentally bottlenecked by repeated acquisitions—requiring total acquisitions equal to the number of scanlines multiplied by the number of temporal averages per column (10 averages) [3]. In [15], the multi-harmonic approach assumes a strict periodicity in the underlying current source, making it ineffective for capturing transient neural anomalies.

Deep learning presents a data-driven regression approach capable of learning complex biophysical signals directly from low-SNR data [25, 26]. For example, convolutional neural networks (CNNs) have been used to isolate electromagnetic interference from ultra-low-field magnetic resonance imaging (MRI) signals [25]. Within AEI, prior work has utilized a one-dimensional (1D) Residual CNN for downstream AE signal classification with respect to stimulus frequencies, focusing on categorical decoding rather than direct signal restoration or denoising [4]. While plane-wave AE tomography has recently incorporated U-Net post-processing to suppress sparse-angle artifacts, such methods operate primarily in the reconstructed image domain rather than restoring raw, low-SNR voltage signals at the channel level from the electrical noise [27]. Although the Gaussian profile of the system noise allows analytical frameworks to serve as statistically optimal linear estimators [3], deep learning learns non-linear feature mappings in a data-driven manner to overcome the limitations of classical statistical model methods [28]. In a simulation study, Nelson [29] reported that the Half Instance Normalization Network (HINet) achieved an average peak SNR (PSNR) improvement of approximately 10 dB over conventional averaging for AE image denoising. Despite these promising preliminary results, the effectiveness of deep learning for denoising experimentally acquired AE signals remains insufficiently investigated. In particular, systematic comparisons between deep learning and classical statistical model-based methods across different acquisition conditions and numbers of repetitions are lacking.

To bridge this gap and unlock deep learning's potential for single-shot, real-time signal restoration, we first construct a comprehensive AE signal dataset to benchmark classical statistical model methods against deep learning methods. Furthermore, we introduce a high-speed temporal acquisition scheme to sample fast-changing electrical waveforms, comparing AEI reconstruction fidelity across spatial and temporal domains to establish a clear, performance-driven guide for future AE signal-enhancement research.

## 2. Methods

To systematically evaluate statistical model and deep learning AE signal restoration, we established a unified benchmarking framework. Using a custom acquisition system, we acquired *ex vivo* bovine muscle AEI datasets across spatial (B-mode) and temporal (M-mode) domains while systematically varying hardware parameters to span a broad range of baseline SNRs. These data were subsequently used to optimize the classic statistical model methods and train deep learning architectures, followed by comparative performance benchmarking using quantitative evaluation metrics.

### 2.1. Specimen preparation

Fresh *ex vivo* bovine muscle was chosen as the target tissue due to its high electrical conductivity along the muscle fibers, thereby maximizing current density and enhancing AE signal generation [20]. Rectangular tissue blocks ($\approx 0.5 \times 0.5 \times 3.0 \text{ cm}^3$) were sliced parallel to the longitudinal fiber direction and aligned symmetrically across the electrode array. To preserve tissue viability, the distal ends of each muscle specimen were immersed in saline, while the remainer of the specimen was submerged in mineral oil (measured speed of sound of $1364 \ m/s$) to ensure acoustic coupling and electric insulation, following the protocol described by Witte et al. [30]. The imaging plane of the array transducer was oriented perpendicular to the muscle fibers for cross-sectional imaging. A total of 23 independent tissue specimens were prepared; 20 were allocated for model training and validation, while the remaining 3 were reserved for testing the generalization boundaries of the trained models.

## 2.2. Acoustoelectric imaging (AEI) instrumentation

AE signal acquisition was performed using a Vantage 256 system (Verasonics; Kirkland, WA, USA) driving a P4-2 phased array (Broadsound; Hsinchu, Taiwan) for ultrasound transmission. Electrical signals were collected using a breakout board (Verasonics; Kirkland, WA, USA). The configuration of the electrical current supply, electrical current measurement, and signal conditioning circuits was adapted from our previous work [23], with the post-differential-amplifier signal routed directly to the breakout board via a customized coaxial cable. To minimize external electromagnetic interference (EMI) while accommodating the signal cables, a custom 3D-printed enclosure shielded with aluminum foil was designed, implemented, and grounded to the chassis of the Verasonics system. Calibration was performed prior to the experiments to map the input-to-output signal amplitude response of the Verasonics breakout board at the SMA interface.

The experimental phantom setup featured a custom 3D-printed chamber equipped with interchangeable transducer holders to provide adjustable distances between the transducer face and the target, as shown in Fig. 1. Within the chamber, four parallel platinum (Pt) wire electrodes served as the electrical interface: the two outer electrodes functioned as receivers, while the central pair provided the injection current.

## 2.3. Acoustoelectric (AE) signal acquisition schemes

Two distinct image acquisition schemes—designed to optimize spatial mapping (B-mode) and temporal dynamics (M-mode), respectively—were developed. Both acquisition schemes utilized focused ultrasound beams, with the focal depth set $2.5 \ mm$ above the electrode plane to align the focus along the specimen’s midline. The acoustic transmit waveform consisted of a single-cycle pulse at $2 \ MHz$. Given the one-way ultrasound propagation inherent to acoustoelectric modulation, the signal acquisition window was restricted to 32 ultrasound wavelengths ($43.616 \ mm$).

To examine the effects of varying acoustic pressures and electrical current density, a custom Python script (v3.13) was developed to orchestrate automated parameter sweeps by dynamically interfacing with the Verasonics control software and the external function generator (33220A; Agilent, Santa Clara, CA, USA) via USB.

### 2.3.1. Spatial-domain (B-mode) acquisition scheme

The spatial-domain acquisition scheme (B-mode) was designed to capture AE signals in the cross-sectional views of the muscle sample (Fig. 2(a)). Consistent with our previous work [23], line-by-line focused transmission and AE voltage traces per scanline were performed. Because of the tissue's capacitive characteristics, the phase shift of the current relative to the applied voltage was measured and logged using an oscilloscope (DSOX3024T; Keysight, Santa Rosa, CA, USA) and a current probe (N2783B; Keysight, Santa Rosa, CA, USA) to temporally align the electrical current and acoustic pressure peaks. The resulting spatial pixel resolution was $0.32 \ mm \times 0.1704 \ mm$. To cancel out common-mode noise, raw AE signals acquired at the positive injection current peaks were subtracted from those acquired at the negative peaks.

### 2.3.2. Temporal-domain (M-mode) acquisition scheme

To track fast-changing electrical variations, a temporal-domain acquisition scheme (M-mode) was developed to achieve high temporal resolution as shown in Fig. 2(a) and (b). For this scheme, the ultrasound beam was focused at the midpoint of the muscle sample, positioned coaxially with the central transducer element. Acoustic pulses were transmitted immediately upon receipt of a synchronization trigger.

AE signals were acquired at a pulse repetition frequency (PRF) of $10\ kHz$ for a total of $12{,}800$ acoustic firings, yielding a total acquisition window of approximately $1.28\ s$. Fig. 2(b) shows a $2\ s$ waveform window, and $0.2\ s$ zero-current padding period was introduced at the beginning of the sequence to acquire baseline noise. The AE traces from 1,000 firings within the 0.2 s zero-current period were averaged, and the resulting baseline trace was subtracted from all traces in the acquisition. The injected electrical current consisted of 5 cycles of a $10\ Hz$ sinusoid, followed by 15 cycles of a $30\ Hz$ sinusoid. These choices represent typical frequency bands observed in physiological brain activities. The final 0.8 s of the $2\ s$ waveform contained no injected current. For each parameter permutation, these temporal acquisitions were repeated eight times to investigate the relationship between the number of repeated measurements and denoising performance. The parameter permutations were designed to establish varying baseline SNR conditions, as detailed in Section 2.3.3.

### 2.3.3. Parameter Sweeping

Variations in SNR were achieved by sweeping the transducer driving voltage ($V_{hv}$) and the function generator output voltage ($V_{FG}$), the latter of which directly scales the current density within the sample. The $V_{FG}$ was capped at $7\ V_{pp}$ to prevent saturation of the power amplifier, while the $V_{hv}$ was swept up to a maximum of $50\ V$.

A pilot study evaluated three muscle samples submerged in mineral oil. For each sample, the localized current density was calculated by dividing the measured current profile by its cross-sectional area from B-mode ultrasound images. Figure 2(d) shows that a $V_{FG}$ of 5 V produces local current densities below the reported lesion threshold of 14.29 $mA/cm^2$ for prolonged cathodal transcranial direct current stimulation in rats [31].

Acoustic pressure fields generated by the P4-2 array transducer at different driving voltages were measured in de-ionized water using an AIMS III scanning tank and an HGL-0400 hydrophone with AG-2020 pre-amplifier (Onda, Sunnyvale, CA, USA). To account for differences in acoustic properties between medium, these measured pressure fields served as source parameters in a k-Wave acoustic simulation model (v1.4.1) to simulate the pressure within the experimental mineral oil environment. Figure 2(c) shows that the $V_{hv}$ of $50$ V remained within the FDA’s diagnostic ultrasound Mechanical Index (MI) safety limit of 1.9, while a $30$ V maintained the MI below 0.9.

To ensure a comprehensive and representative training dataset, we conducted spatial pilot sweeps over a dense grid: $V_{hv}$ of $\{3.2, 6.4, 10, 20, 30, 40, 50\}$ V and $V_{FG}$ of $\{0.1, 0.5, 1, 3, 5, 7\}$ V. SNR was computed via Eq. 1 over the regions-of-interests (ROIs) in Fig. 2(e), utilizing peak signal amplitude instead of the mean to align with established benchmarks [3] and accurately quantify local maximum acoustic-electric modulation. Because SNR plateaued beyond 2048 averages, this temporal averaging threshold was selected to generate the high-quality target images used for training. The final grid utilized for baseline training consisted of $V_{hv} \in \{3.2, 10, 30, 50\}$ V and $V_{FG} \in \{0.5, 1, 5, 7\}$ V.

$$SNR = 20 \log_{10} \left( \frac{\max(|s_{RF(x,y)}|)}{\sqrt{\frac{1}{N} \sum_{i=1}^{N} {n_i}^2}} \right), \qquad Eq. 1$$

where $\max |s_{\mathrm{RF}}(x, y)|$ is the peak absolute amplitude of the raw AE signal in the signal ROI ($s_{\mathrm{ROI}}$), $n_i$ represents the value of the $i$-th pixel within the noise-only ROI ($n_{\mathrm{ROI}}$), and $N$ denotes the total pixel count within $n_{\mathrm{ROI}}$.

### 2.3.4. Robustness and Generalization Testing Protocols

To evaluate the models' robustness to physical boundary changes, three separate testing paradigms were devised using the final three tissue samples. First, the model’s robustness to focal depth was evaluated using Specimen 21 by altering the spatial focus; specifically, the physical transducer-to-specimen distance was decreased from $37.5\ mm$ to $27.5\ mm$ using a custom-sized holder to test the model's tolerance to focal variations. Second, to evaluate compatibility with physics-based SNR enhancements, cascaded dual-polarity wave (CDW) coded excitation was implemented on Specimen 22. This paradigm tested excitation schemes utilizing alternative-polarity firing sequences and systematically evaluated both decode-before-denoise and denoise-before-decode processing pipelines. To characterize performance under the low-SNR typical of CDW operation, the parameter grid was reduced to 3×3 by excluding the highest driving voltage. Third, physiological waveforms were introduced using Specimen 23 to challenge the temporal domain acquisition (M-mode) pipeline with realistic physiological data for 8 repeated measurements. A human EEG waveform containing interictal epileptiform discharges [32] was loaded into the function generator, with the peak-to-peak voltage limits restricted to $6.5\ V$ to strictly comply with hardware transduction thresholds.

## 2.4. Statistical Analysis of Noise

To characterize the noise of the AE instrumentation, its probability density function (PDF) was experimentally analyzed. Baseline noise acquisitions were conducted in the spatial-domain acquisition scheme using a tissue-free phantom. Potential sources of baseline noise included EMI associated with ultrasound transmission and electrical noise coupled from the current-injection circuit. The baseline noise was characterized under three sets of conditions. Set 1 tested all four on/off combinations of ultrasound transmission and the function generator, using transducer drive voltages of 0 and 50 V and function-generator output voltages of 0 and 7 V. Set 2 assessed the effect of excitation level at three voltage pairs $(V_{hv}, V_{FG})$: (10, 1), (30, 5), and (50, 7) V. Set 3 assessed the effect of probe-to-electrode distance at focal depths of 27.5 and 37.5 mm, with voltage held at (50, 7) V. At both distances, the ultrasound focus was positioned 2.5 mm above the electrode plane to match the intended focal position within the tissue specimen. Because standard quantitative normality tests can detect small departures from normality in large datasets [33], departures from a Gaussian distribution were assessed using Q–Q plots, skewness, and excess kurtosis. Each condition comprised 33,554,432 digitized voltage values.

## 2.5. Dataset Preparation & Ground Truth Generation

Because the muscle specimens showed limited variation in the cross-sectional shape, the model was trained on groups of repeated 1D AE voltage traces from individual scanlines. Processing each scanline independently was intended to limit the models’ reliance on recurring two-dimensional shapes in the training images. 128 fast-time samples per scanline were retained, spanning approximately 21.81–43.62 mm in axial depth, with a lateral scanline spacing of 0.32 mm. Separate models were trained for each repetition number group size (M), function generator output voltage ($V_{FG}$) and probe driving voltage ($V_{hv}$). Table 1 summarizes dataset preparation for both acquisition modes. For spatial acquisition, the 20 muscle specimens were split into training, validation, and test sets with a ratio of 15:3:2 to prevent specimen-level data leakage while reserving an adequate volume of data for model evaluation.

### 2.5.1. Spatial-domain (B-Mode) Dataset

Let $k$ index the muscle specimen and let $\mathbf{v} = (V_{\mathrm{FG}}, V_{\mathrm{hv}})$ denote the voltage pair. For each specimen and voltage pair, the spatial acquisition is represented by

$$\mathcal{S}_{k,\mathbf{v}} \in \mathbb{R}^{F \times C \times D}, \tag{Eq. 2}$$

where $F = 2048$, $C = 64$, and $D = 128$. The entry $\mathcal{S}_{k,\mathbf{v}}[f, c, d]$ is the AE voltage at fast-time sample $d$ of scanline $c$ in frame $f$.

For each group size $M \in \{2,4,8,16\}$, $F$ frames were partitioned into $F/M$ nonoverlapping groups of consecutive frames. The input for scanline $c$ and group $i$ was an $M \times D$ matrix $\mathbf{X}_{k,\mathbf{v},i,c}$ with entries

$$\boldsymbol{X}_{k,\boldsymbol{v},i,c}(j, d) = \mathcal{S}_{k,\mathbf{v}}[(i - 1)M + j, c, d], \qquad j = 1, \ldots, M, \quad d = 1, \ldots, D. \tag{Eq. 3}$$

The reference trace $\mathbf{y}_{k,c} \in \mathbb{R}^{D}$ was obtained by averaging all $F$ frames acquired at the highest excitation setting, $\mathbf{v}_{\star} = (7\ \mathrm{V}, 50\ \mathrm{V})$.

$$\mathbf{y}_{k,c}(d) = \frac{1}{F} \sum_{f=1}^{F} \mathcal{S}_{k,\mathbf{v}_{\star}}[f, c, d]. \tag{Eq. 4}$$

All frame groups and voltage pairs for the same specimen and scanline shared this reference trace. Each input matrix $X_{k,v,i,c}$ was z-score normalized using the mean and standard deviation of the full cropped recording for specimen $k$ at voltage pair $\mathbf{v}$. Each reference trace $y_{k,c}$ was z-score normalized using the mean and standard deviation of the full cropped, unaveraged recording for the same specimen at the highest excitation setting. Across 20 specimens and 16 voltage pairs, this yielded $20 \times 16 \times C \times (F/M) = 41{,}943{,}040/M$ input–reference pairs before augmentation.

### 2.5.2. Data Augmentation

As illustrated in Fig. 2(h), a data augmentation pipeline included intra-sample circular shifting ($p = 0.7$) and inter-sample superposition ($p = 0.3$). These strategies were adapted from established ECG augmentation methods [34] because ECG waveforms share key structural characteristics with many other biomedical time-series signals. Furthermore, these augmentation strategies emulate expected real-world variations, thereby improving the robustness of the artificial neural networks to challenges, such as specimen-probe distance shifts and simultaneous detection of multiple targets. The inter-sample superposition process combined two source input–reference pairs using weight $w \sim \mathcal{U}(0.4,0.6)$ to generate augmented signal $\left[X_{aug,y_{aug}}\right] = w[X_1, y_1] + (1 - w)[X_2, y_2]$. Because the target AE signal was localized within the lower one-third of the channel dimension, the augmentation procedures were constrained to preserve signal integrity; specifically, circular shifts were bounded to avoid clipping active waveforms, and inter-sample superpositions were configured to prevent destructive overlap between distinct signal zones. Finally, these augmentation procedures were applied only to the training set, followed by reshuffling of the augmented training data.

### 2.5.3. Temporal-domain (M-Mode) Dataset

For each specimen and excitation pair, the temporal acquisition is represented by

$$\mathcal{T}_{k,\mathbf{v}} \in \mathbb{R}^{A \times T \times D}, \qquad (A, T, D) = (8, 12800, 128). \tag{Eq. 5}$$

Here, A = 8 is the total number of repeated acquisitions, with a = 1, …, A denoting an individual acquisition; T = 12,800 is the number of ultrasound firings per acquisition, with t = 1, …, T denoting the firing position along slow time; and D = 128 is the number of retained fast-time samples per AE trace, with d = 1, …, D denoting the sample position within a trace. The indices a, t and d are used in the input definitions below. The temporal recordings were used to evaluate models trained using spatial-acquisition data. The input group size M specifies the number of traces supplied to the model and takes values of 2, 4 or 8.

**Scheme 1 (between acquisitions).** At each firing index $t$, we stacked traces from the same slow-time position across $M$ repeated acquisitions. For each nonoverlapping acquisition group $i = 1, \ldots, A/M$, the input was

$$\boldsymbol{X}^{(1)}_{k,\mathbf{v},i,t}(j, d) = \mathcal{T}_{k,\mathbf{v}}[(i - 1)M + j, t, d], \qquad j = 1, \ldots, M. \tag{Eq. 6}$$

**Scheme 2 (within one acquisition).** At each firing index $t$, we stacked $M$ consecutive traces from acquisition $a$. Let $\tilde{\mathcal{T}}_{k,\mathbf{v}}$ denote $\mathcal{T}_{k,\mathbf{v}}$ extended by reflection at the first and last slow-time indices of each acquisition. The input was

$$\boldsymbol{X}^{(2)}_{k,\mathbf{v},a,t}(j, d) = \tilde{\mathcal{T}}_{k,\mathbf{v}}\left[a, t - \frac{M}{2} + j - 1, d\right], \qquad j = 1, \ldots, M. \tag{Eq. 7}$$

Per specimen and voltage pair, Scheme 1 yielded $(A/M)T$ inputs and Scheme 2 yielded $AT$ inputs. Z-score normalization was applied to $\boldsymbol{X}^{(1)}_{k,\mathbf{v},i,t}$ for each group of M acquisition and $\boldsymbol{X}^{(2)}_{k,\mathbf{v},a,t}$ within each acquisition before inference. Nine of the 16 acquired voltage pairs were included in the temporal analysis with both the smallest probe driving voltage ($V_{hv}$) and function generator voltage ($V_{FG}$) excluded.

## 2.6. Statistical Signal Restoration Methods

Three classical analytical denoising methods were selected as performance benchmarks: Inverse Filtering, WF, and SVD. Prior to processing, raw electrode voltage trace data were bandpass filtered with the lower and upper cut-off frequencies of 1.5 MHz and 2.5 MHz. The optimal filter coefficients and SVD cutoff rank $k$ were determined from the training subset by minimizing the mean squared error (MSE) relative to the ground-truth targets. The 1D and 2D adaptive WF implementations were based on the local-variance framework described by Farha et al. [3], with window sizes of 31 and 17×31, respectively, corresponding to the optimal window length of 5.2 mm in the literature. The 2D adaptive WF was applied only to spatial-mode acquisition data.

## 2.7. Deep Learning Methods for Denoising

Five distinct neural network architectures (Fig. 3) were selected for the denoising task: a Dense Neural Network (DNN), a 1D Convolutional Neural Network (1D-CNN), a U-Net, a Residual U-Net (Res U-Net), and a 1D Denoising Vision Transformer (ViT).

The DNN consists of two hidden layers with widths adjusted dynamically ($W_1 = \min(1024, M \times 64)$, $W_2 = \min(512, W_1/2)$) to scale with the input repetition grouping factor ($M$). Both layers are integrated with Rectified Linear Unit (ReLU) activations, batch normalization, and dropout regularization (at $0.4$ and $0.3$ for layers 1 and 2, respectively). The 1D-CNN features two sequential 1D convolutional layers (kernel size = 3, with zero-padding, ReLU activation, and batch normalization) whose channel counts adjust dynamically ($C_1 = \max(32, M \times 16)$, $C_2 = \max(16, M \times 8)$) to extract localized features, followed by a flattening step and two dense layers ($W_1 = 128 \times \max(16, M \times 8)$, $W_2 = \max(128, M \times 32)$) for target regression. The classic 2D U-Net and Residual U-Net configurations [35, 36] were adapted into 1D topologies; the U-Net utilizes 1D convolutions with zero-padding to maintain dimension parity, incorporating LeakyReLU activations ($\alpha = 0.01$) to effectively preserve negative signal values. To reconstruct clean signal profiles from highly degraded background noise, the 1D Denoising ViT with 2 layers and 4 heads adapted the core patch-extraction and multi-head self-attention mechanisms of the Vision Transformer [37] and Masked Autoencoder [38] to continuous multi-channel sequences, terminating in a dense reconstruction head that mapped latent tokens back to physical coordinates.

Because the target AE signal waveforms naturally oscillate symmetrically around zero, Mean Absolute Error (MAE) was chosen as the loss function, and the output layer utilized a linear activation function. All deep learning models were developed in PyTorch(2.11.0) or Keras(3.13.2) and executed on an NVIDIA L4 GPU with 22.5G VRAM.

## 2.8. Evaluation Metrics

The primary evaluation metric in spatial acquisition mode was the SNR analyzed on the 2D RF data, as shown in the Eq. 1. MSE, PSNR, and Structural Similarity Index Measure (SSIM) were also calculated on the 2D RF data to quantify reconstruction accuracy and structural integrity.

For temporal acquisition mode, where the target is a time-varying waveform rather than a static spatial profile, the Modified Normalized Cross-Correlation ($mNCC$), as in Eq. 8, was developed to evaluate how the denoised signal tracks the complex multi-frequency injected current waveform and can be differentiated from the background noise, similar to the minimum current detecting method from Farha et al. [3].

$$mNCC = NCC_{\text{sig}} - \left(\mu_{\text{bg}} + 2\sigma_{\text{bg}}\right) \qquad Eq. 8$$

where $NCC_{sig}$ represents the peak normalized cross-correlation coefficient obtained using matched filtering between the denoised signal and the known injected source waveform. The background parameters ($\mu_{bg}$ and $\sigma_{bg}$) represent the mean and standard deviation of the cross-correlation scores calculated within the non-signal background regions above the signal. The $mNCC$ was computed independently for each reconstructed map and subsequently averaged across input groups within each acquisition setting.

# 3. Results

## 3.1. Statistical Analysis of Noise

The Q-Q plots (Fig. 4) and statistical results (Table 2) demonstrate that the system noise closely followed a Gaussian distribution as both the skewness and excess kurtosis values remain close to zero across all tested conditions. Furthermore, the mean and standard deviation of the noise distribution exhibited negligible variation across instrumentation configurations, transducer excitation levels, and focal positions (Table 2).

## 3.2. Denoising in the Spatial Acquisition Mode

We evaluated the spatial-mode denoising performance in AE signal reconstruction fidelity both qualitatively (Fig. 5(a)) and quantitatively (Fig. 5(b) and Table 3) with different input conditions.

### 3.2.1. Input Conditions Dependent Performance

To investigate how denoising performance depends on the initial signal quality, linear regression was performed between the baseline input SNR obtained from the simple averaging method and the corresponding SNR gain achieved by each denoising method (Fig. 5(b)). The analysis was restricted to the baseline SNR range from the lowest available baseline SNR in the dataset to 15 dB. The upper bound of 15dB was selected because the SNR gain increased approximately monotonically within this range, whereas at higher baseline SNR values, the gain was found to plateau or decrease. Consequently, the regression slope quantifies the sensitivity of denoising performance to the initial signal quality, with larger slopes indicating a greater increase in achievable SNR gain for a given increase in baseline SNR.

We fitted linear models to observations with baseline SNR below 15 dB to describe the low-SNR region of Fig. 5(b). Within this range, Res U-Net had the steepest fitted slope (12.04), followed by the U-Net (11.44) and DNN (10.77). Gains varied across acquisition settings at similar baseline SNRs.

### 3.2.2. Quantitative Metric Evaluation

The overall performance of both analytical and deep learning methods improved with increasing frame repetitions ($M$), indicating that more input frames enable better and more effective characterization of the underlying noise pattern and more accurate separation of the target signal from background noise. Under ultra-low repetition conditions ($M = 2$), Res U-Net achieved the highest SNR (39.15 dB) and SSIM (0.903), while U-Net achieved the lowest MSE (0.265) and highest PSNR (32.27 dB). As the frame count increased to a low-to-medium repetition volume ($M = 4$), ViT achieved the highest SNR (42.67 dB), while U-Net achieved the lowest MSE (0.245), highest PSNR (33.00 dB), and highest SSIM (0.907).

While most methods benefit from increasing $M$, their performance gains differed (Fig. 5(a)). Res U-Net SNR fell from 39.15 to 37.99 dB between M = 2 and 4. ViT peaked at M = 4. At M = 8 and 16, Res U-Net led all four reported spatial metrics before rounding.

## 3.3. Temporal Acquisition Denoising

Figure 6(a) shows the spatiotemporal (or, M mode) AE maps reconstructed from data acquired in the temporal acquisition mode. Because the spatial-acquisition mode experiments showed that signals acquired at the lowest transducer excitation and function generator voltage settings exhibited poor readability, the evaluation for the temporal-acquisition mode was restricted to the remaining nine parameter combinations.

For simple averaging, mean mNCC was 0.1339 under Scheme 1 and 0.1220 under Scheme 2. The Scheme 1 value was 9.8% higher relative to Scheme 2. U-Net achieved the highest mean mNCC at each M under both schemes. Across M, U-Net ranked first (0.1474 and 0.1394 for Schemes 1 and 2, respectively), followed by Res U-Net (0.1365 and 0.1292) and Wiener filtering (0.1341 and 0.1229) (Table 4).

## 3.4. Generalization Test

Figure 6(b) and Table 5 show qualitative and quantitative findings from the generalization test. When evaluated on a specimen positioned at a shallower imaging depth of $27.5\ mm$, the U-Net successfully reconstructed the target profile and achieved the highest SNR ($36.64\ dB$).

For experiments incorporating CDW-coded excitation, two processing pipelines were investigated: decode-then-denoise and denoise-then-decode. In the decode-then-denoise pipeline, the Res U-Net achieved the highest output SNR ($24.54\ dB$). In contrast, in the denoise-then-decode pipeline, conventional analytical filters (1D WF, $16.77\ dB$) outperformed the deep learning models.

For the temporal acquisition mode with a realistic EEG waveform, U-Net recovered the prominent transient peak in the injected EEG waveform (Fig. 6(d)). However, the corresponding $mNCC$ scores from best-performer U-Net (scheme 1: 0.0661, scheme 2: 0.0690) were lower than those obtained in the experiments with sinusoidal waveforms (scheme 1: 0.1474, scheme 2: 0.1394).

# 4. Discussion

## 4.1. Interpretation of Results and Architectural Insights

The results indicate that the preferred denoising method depends on the acquisition mode, input repetition number and evaluation metric. In spatial acquisition, Res U-Net achieved the highest mean SNR of 42.16 dB, exceeding simple averaging by 27.52 dB, and the best mean MSE, PSNR and SSIM (Table 3). However, U-Net achieved the lowest MSE and highest PSNR at $M = 2$ and 4, while the evaluated ViT achieved the highest SNR at $M = 4$. The differences in these rankings show that reducing background noise and preserving the signal envelope are related but distinct objectives; a higher SNR does not necessarily correspond to the lowest reconstruction error.

The performance of U-Net and Res U-Net is consistent with the combination of local feature extraction, context captured through successive encoder stages, and retention of fine-scale information through skip connections. Residual connections may also facilitate reconstruction in the deeper Res U-Net. These features offer plausible explanations for the observed performance, but their individual contributions were not isolated in this comparison.

Initial signal quality also influenced the relative SNR gains (Fig. 5(b)). Because baseline SNR varied with excitation settings and repetition number, an advantage within a particular SNR range does not imply an advantage at every setting with the same $M$. For 1D WF, 1D-CNN, ViT and Res U-Net, the coefficients of determination were $R^2 = 0.959$, 0.631, 0.550 and 0.620, respectively. The scatter around these fits indicates that they describe qualitative trends within this dataset and should not be treated as fixed analytical boundaries for selecting a denoising method.

In temporal acquisition, U-Net achieved the highest mean mNCC under both Scheme 1 (0.1474) and Scheme 2 (0.1394), followed by Res U-Net and Wiener filtering (Table 4). Here, mNCC evaluates correspondence with the injected waveform relative to background correlation. Scheme 2 groups neighboring firings within one acquisition, so it can be applied without repeating the injected waveform. The lower mean mNCC of the five neural networks under this scheme suggests a trade-off between waveform agreement and the need for repeated acquisitions. The different rankings in spatial and temporal acquisition support selecting and validating a model against the intended acquisition scheme and reconstruction objective.

## 4.2. Generalization and Physics-Based Synergy

The generalization test highlighted the clinical translation potential of deep learning models in acoustoelectric brain imaging. The networks effectively accommodated acoustic focus shifts (e.g., focal depth from $37.5\ mm$ to $27.5\ mm$) without requiring geometrically matched training sets, indicating their capacity to learn acoustic wave propagation features rather than rigid spatial priors.

For the injected EEG waveform, the lower mNCC scores despite preservation of the prominent transient peak suggest that finer waveform variations may have been smoothed during reconstruction. This interpretation remains qualitative: mNCC also reflects background suppression. Recovery of a visible peak should therefore be complemented by an assessment of waveform fidelity when evaluating temporal denoising.

The integration of deep learning with physics-based signal enhancement—specifically CDW-coded excitation—revealed an architectural vulnerability. On Specimen 22, Res U-Net achieved the highest output SNR when decoding preceded denoising (24.54 dB). When denoising preceded decoding, 1D WF achieved the highest output SNR (16.77 dB). Both methods had lower SNR in the second pipeline, but the decrease was smaller for 1D WF (4.64 dB) than for Res U-Net (10.72 dB). One possibility is that the undecoded inputs differed from the spatial traces used to train the networks, whereas the local-variance filter did not depend on these training examples. Input SNR may also have differed between processing stages. The present comparison cannot separate these effects or establish a role for phase distortion.

To harvest the dual benefits of coded excitation and deep learning, denoising models should either be placed downstream of physical decoding, or specifically trained on raw, un-decoded coded-excitation datasets to map phase-reversal patterns natively.

## 4.3. Comparison with Prior Art & Baseline Limitations

Using a similar correlation-based detection criterion to that employed by Abu Farha et al. [3], the present study evaluated AE signal detectability across different excitation conditions. However, the injected currents investigated in this study were considerably higher than the minimum detectable current of 28 μA reported in their transcranial configuration. Differences in phantom geometry, electrode characteristics, and hardware front-end gain may contribute to the observed differences in signal sensitivity.

Although this study utilized *ex vivo* muscle tissue samples as the primary target, the fundamental AE interaction mechanisms are anticipated to mirror those found in nerve tissues. Furthermore, because our noise analysis demonstrates that background interference remains Gaussian across varying operating states, the deep-learning models evaluated in this work exhibited high robustness to instrumental variations. Hence, the denoising properties of the evaluated network architectures show strong potential for adaptation to alternative AE and ABI configurations.

We also acknowledge experimental limitations regarding our biological sample phantoms. *Ex vivo* muscle tissue exhibits minor structural variations mainly due to manual slicing, muscle fiber orientation, and sarcolemma boundaries. Additionally, the tissue is susceptible to degradation or micro-burning during prolonged experimental protocols due to high electrical current density and localized acoustic thermal deposition. While these physical variations did not compromise our primary objective of generating a broad range of SNR conditions for model training, future studies would benefit from highly standardized, stable tissue-mimicking phantoms to isolate biological tissue degradation from model performance.

## 4.4. Future Directions: Unsupervised and Task-Driven Architectures

While this study established a baseline using supervised regression, obtaining high-quality targets through extensive averaging (e.g., $N = 2048$ averages) as surrogate ground truth is often infeasible in active clinical or *in vivo* settings.

To bridge this gap, future work should explore unsupervised and self-supervised learning approaches, such as Noise2Noise [39] or Masked Autoencoders (MAE) [38], which could be trained directly on noisy clinical acquisitions without target signals. Furthermore, implementing physical loss terms via Generative Adversarial Networks (GANs) [40] —by incorporating the wave equation or the AE coupling coefficient directly into the generator's loss function—could prevent the "over-smoothing" of sub-millisecond fluctuations observed in our real-world EEG waveform experiment. Moreover, rather than processing isolated 1D channels, models can be structured to learn entire 2D RF frames across successive temporal firings. Utilizing 3D (2D+t) convolutions or recurrent architectures will allow networks to leverage the high spatiotemporal correlation of acoustic fields, leading to even greater single-shot reconstruction fidelity.

# 5. Conclusions

This study compared analytical methods and five neural network architectures for denoising AE signals acquired from *ex vivo* muscle specimens in spatial and temporal acquisition modes. The temporal recordings were used to evaluate models trained using spatial-acquisition data. Res U-Net achieved the best mean spatial reconstruction performance, whereas U-Net achieved the highest temporal mNCC scores under both acquisition schemes. Performance varied with input signal quality, repetition number and evaluation metric, indicating that method selection should reflect the intended acquisition and reconstruction task.

Generalization tests showed that U-Net reconstructed the target at a shallower focal depth and recovered the prominent transient peak in an injected human EEG waveform. However, the lower mNCC scores for EEG than sinusoidal waveforms, together with the dependence of CDW performance on processing order, indicate limitations in transferring the models across signal types and acquisition conditions. These findings support further evaluation of U-Net and Res U-Net for AE signal restoration. Future work should assess temporal waveform fidelity and generalization to *in vivo* recordings, and investigate training strategies that reduce dependence on extensively averaged reference signals.

# Acknowledgement

This work was supported in part by the Hong Kong RGC General Research Fund (project no. 17121125). Mr. Baiqian Qi and Dr. Wei Yi Oon are supported by Hong Kong PhD Fellowship Scheme (HKPFS) and HKU Presidential Scholarship (HKUPS). We would like to thank Dr. Yuchen Tang for her generous guidance on the AE Acquisition and P4-2 pressure field measurement, Mr. Jun Zhou for his guidance on statistical testing, and Mr. Bingze Dai for his insightful discussion on the k-Wave simulation.

# Figures

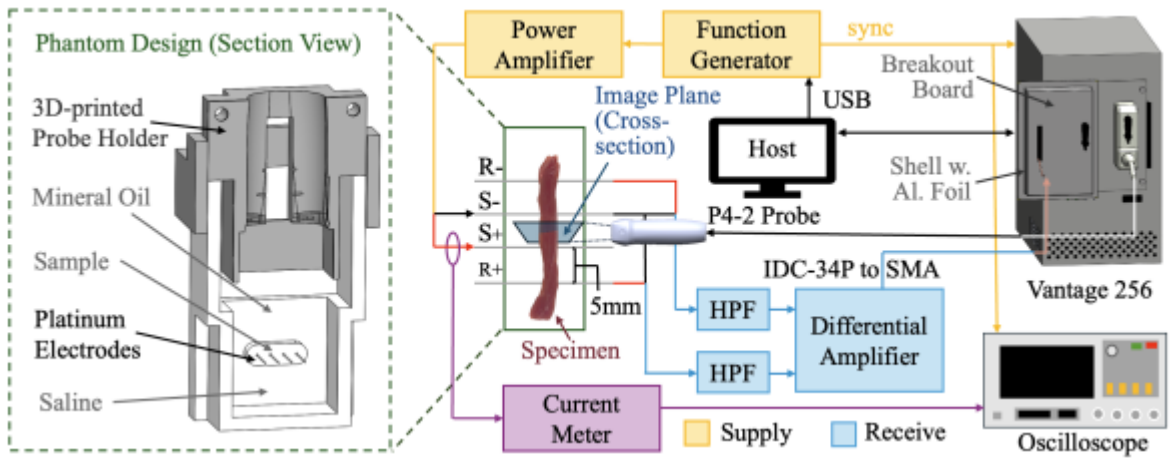

**Figure 1. Experimental setup for acoustoelectric (AE) imaging. (**Left) Cross-sectional schematic of the custom-designed 3D-printed phantom chamber. The setup details the interchangeable probe holder, the relative positioning of the four-platinum-electrode array, and the spatial isolation of the mineral oil coupling medium from the underlying saline reservoir. (Right) System-level block diagram of the synchronized electrical stimulation and acoustoelectric signal acquisition chain. The function generator and power amplifier supply a controlled excitation current across the inner electrodes (S±). The resulting AE modulated voltage is captured at the outer receiver electrodes (R±), routed through 0.23-MHz high-pass filters (HPF) and a differential amplifier to eliminate common-mode noise, and digitized via the breakout board of the Vantage 256 system.

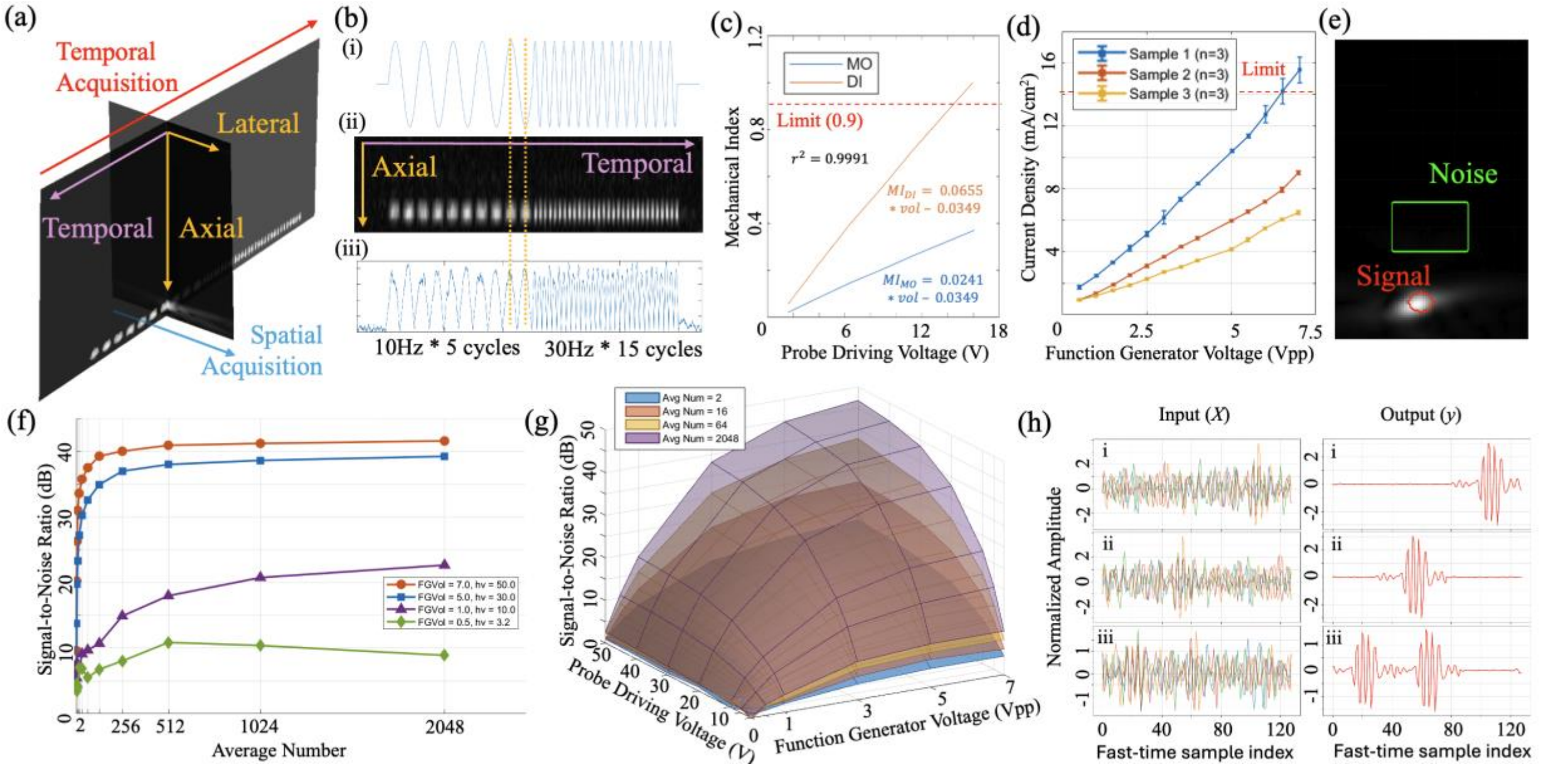

**Figure 2. Multi-mode acquisition protocols, safety evaluation, and signal-to-noise ratio (SNR) analysis.** (a) Spatiotemporal coordinate representation illustrating the dual acquisition schemes: a 2D spatial imaging plane (axial-lateral coordinates) and a continuous 1D high-speed temporal acquisition axis. (b) Validation of the temporal acquisition mode (M-mode) showing: (i) the programmed current waveform containing a 5-cycle 10 Hz segment and a 15-cycle 30 Hz segment; (ii) the corresponding raw high-frame-rate RF temporal sequence displayed as a function of axial depth; and (iii) the extracted signal envelope tracking the injected multi-frequency current. (c) Safety evaluation of the system. Mechanical Index (MI) as a function of transducer driving voltage, comparing experimentally measured values in deionized water (DI) and their projected values in mineral oil (MO) against the diagnostic safety threshold (red dashed line). (d) Localized tissue current density as a function of function-generator peak-to-peak voltage ($V_{pp}$) across three *ex vivo* muscle specimens. The red dashed line indicates the reported lesion threshold of 14.29 $mA/cm^2$ for prolonged cathodal transcranial direct current stimulation in rats [31]. (e) Representative spatial RF frame showing the signal region of interest (ROI; red outline) and background noise ROI (green box) used for quantitative SNR calculations. (f) Spatial SNR improvement as a function of the ensemble averaging threshold (N) for selected parameter combinations. (g) 3D surface plot showing the coupled dependence of baseline SNR on transducer driving voltage, function generator voltage, and the number of frames for averaging. (h) Channel-level data augmentation strategies. Paired input matrices ($X$, left) and target vectors after z-score normalization ($y$, right) are shown for three training scenarios: (i) original baseline data, (ii) intra-sample circular shifting, and (iii) inter-sample superposition.

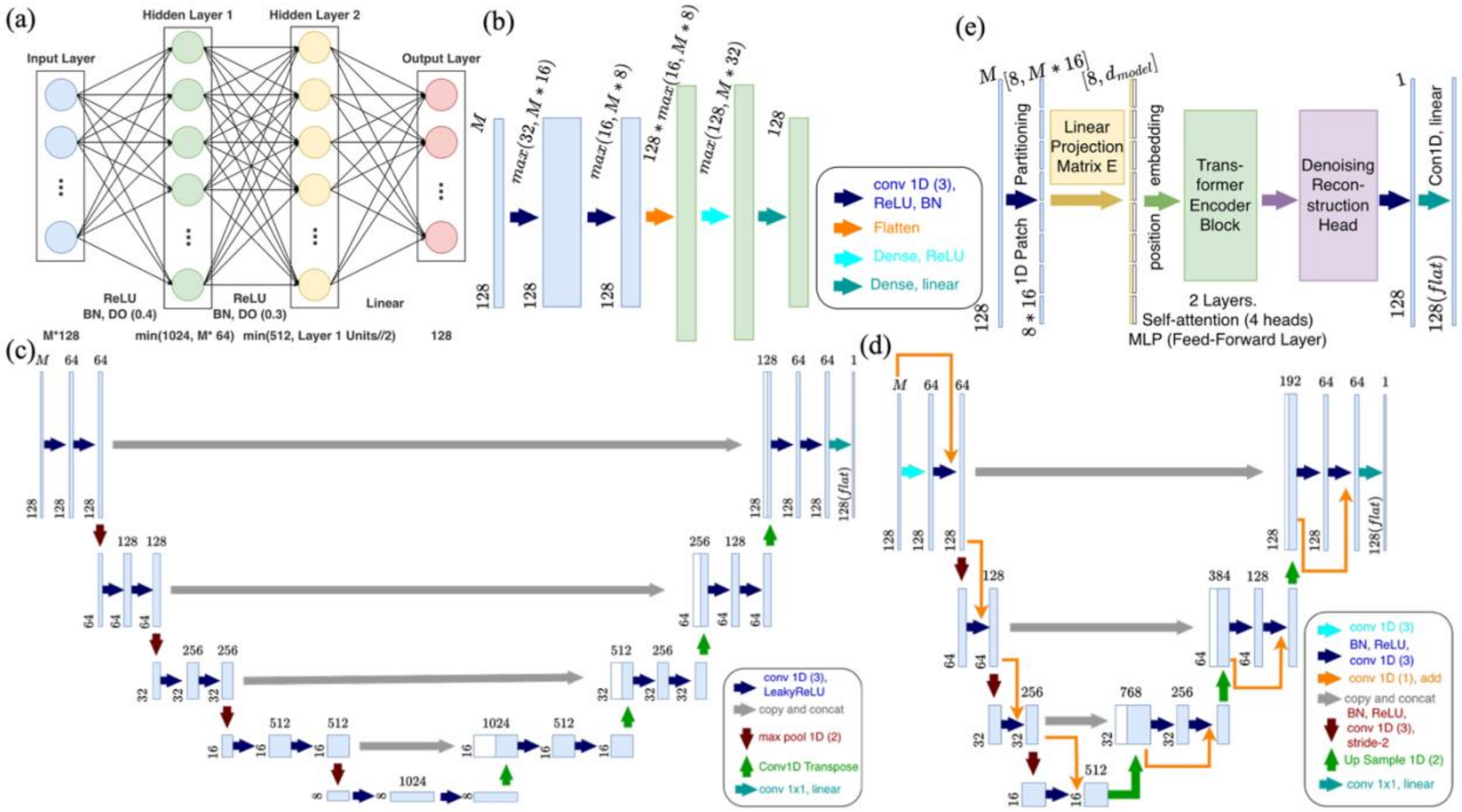

**Figure 3. Detailed schematics of the five benchmarked neural network architectures for acoustoelectric (AE) signal denoising**: (a) A Dense Neural Network (DNN) with a funnel-shaped architecture comprising two hidden layers, incorporating Batch Normalization (BN), Dropout (DO), and dynamic unit scaling based on the input repetition size ($M$); (b) A 1D Convolutional Neural Network (CNN) with dynamically scaled feature-channel dimensions based on the input repetition size; (c) A 1D U-Net employing hierarchical encoder-decoder pathways with progressive downsampling via max-pooling and hierarchical multi-scale feature concatenation (copy and concat) through skip connections to reconstruct denoised 1D signals; (d) A 1D Deep Residual U-Net (Res U-Net) incorporating identity shortcut connections (residual addition blocks) to mitigate gradient degradation across deeper network layers; and (e) A 1D Denoising Vision Transformer (ViT) that partitions the raw input sequence into eight distinct patches ($P = 16$) and passes them through learned positional embeddings and a 2-layer multi-head self-attention encoder prior to dense reconstruction.

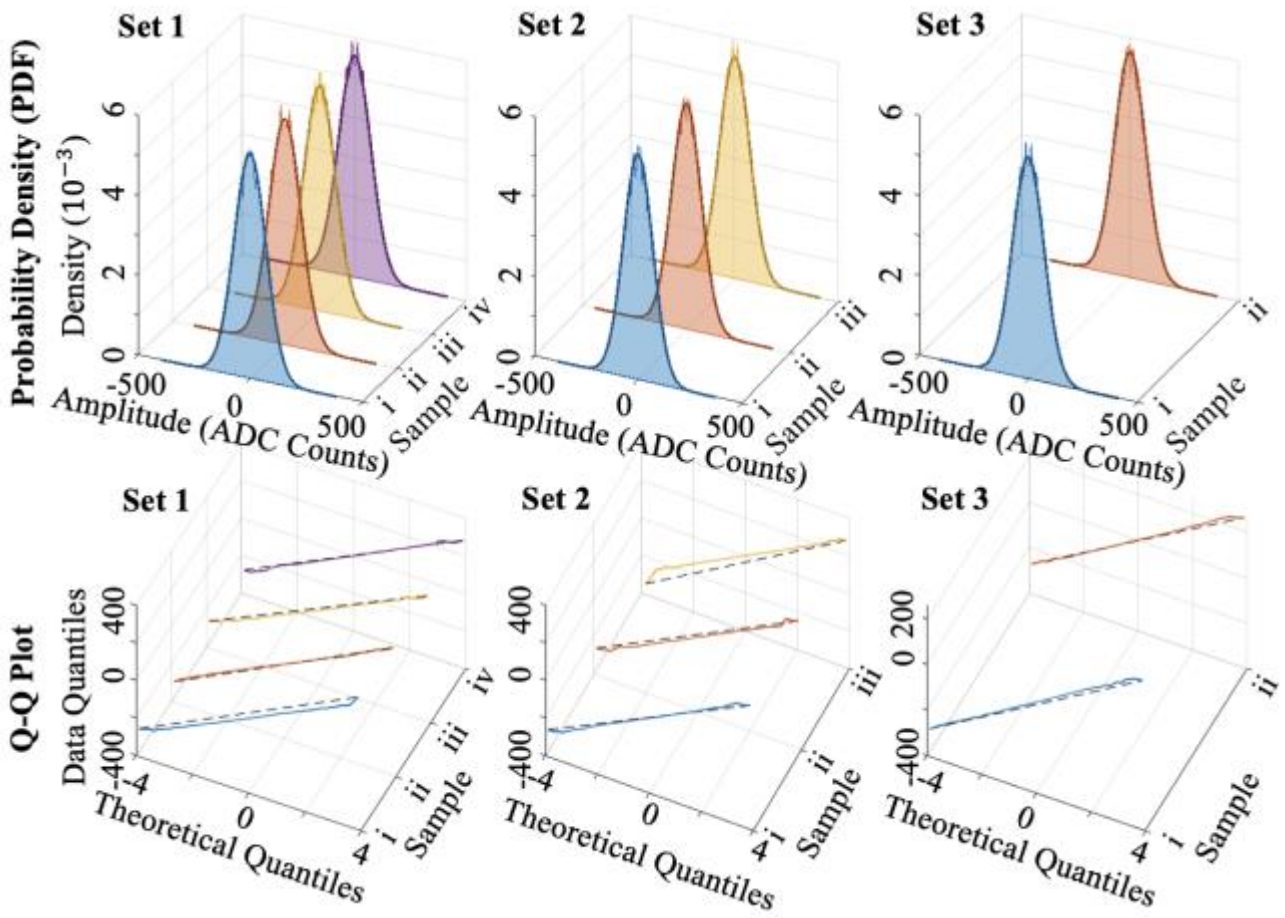

**Figure 4 Statistical distribution and Gaussianity analysis of system noise**. Probability density functions (PDFs; top row) and corresponding quantile-quantile (Q-Q) plots (bottom row) of the system noise, measured experimentally under three conditions. Amplitudes and observed quantiles are expressed in ADC counts: (a) Set 1: different function generator (FG) and ultrasound probe (hv) activation states (i: both inactive; ii: FG active, hv inactive; iii: FG inactive, hv active; iv: both active); (b) Set 2: different acoustic and electrical drive amplitudes (i: [hv, FG] = [10V, 1V]; ii: [30V, 5V]; iii: [50V, 7V]); and (c) Set 3: different ultrasound focal positions (i: focal depth = 27.5mm; ii: focal depth = 37.5mm). Noise baselines were recorded in spatial imaging mode using a tissue-free phantom under identical hardware configurations. Distribution normality was assessed using multi-sample Q-Q plots against the theoretical Gaussian distribution (dashed lines), demonstrating the Gaussian characteristics of the measured system noise.

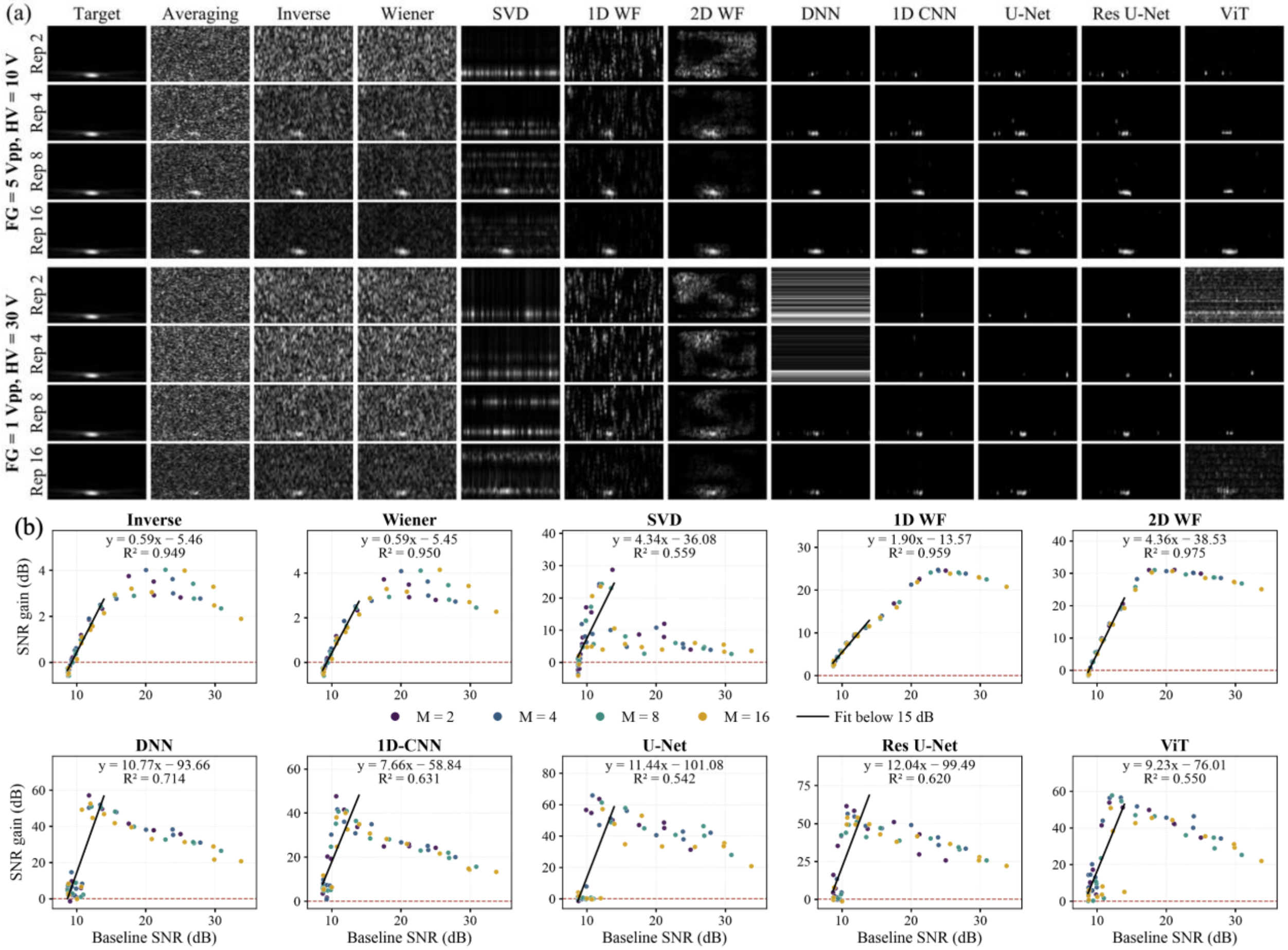

**Figure 5. Qualitative and quantitative evaluation of denoising performance in the 2D spatial acquisition mode.** (a) Visual comparison of 2D reconstructed spatial images generated by typical analytical filters and deep learning architectures. Performance is evaluated across different frame repetitions ($M \in \{2,4,8,16\}$) under two hardware parameter permutations, where the target reference (N=2048 frame averages) is shown in the leftmost column. FG is for function generator voltage in Vpp, and hv is for ultrasound driving voltage in V. (b) Quantitative evaluation of SNR gain ($SNR\ output\ -\ baseline\ SNR$) as a function of the baseline input SNR. The red dashed line indicates the 0 dB threshold corresponding to no SNR improvement. Solid black lines represent linear regression fits applied to data points with baseline SNR values below 15 dB, highlighting denoising performance trends in the low-SNR regime. Regression equations and corresponding $r^2$ values are reported in each plot.

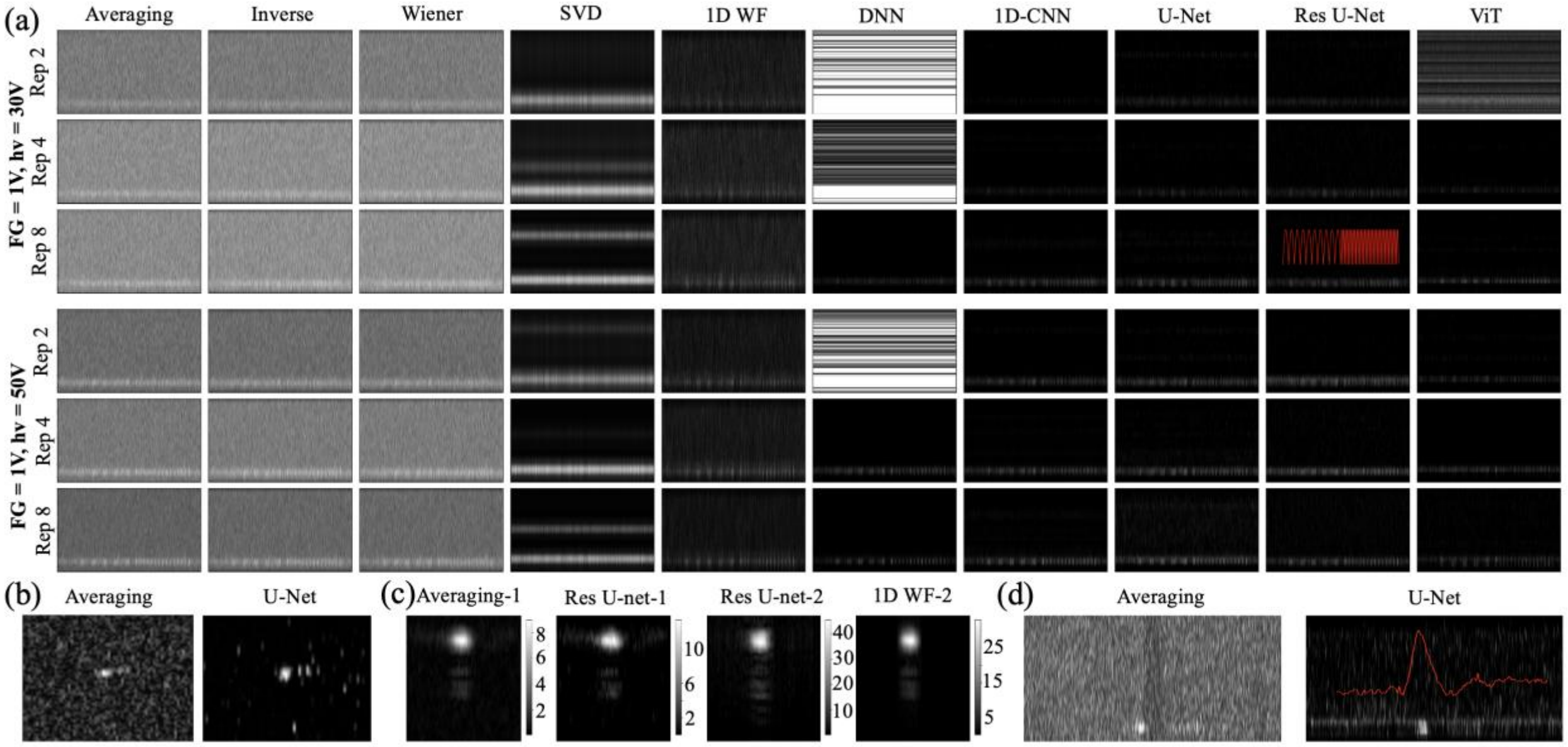

**Figure 6. Performance in the temporal acquisition mode and evaluation of model generalizability.** (a) Visual comparison of temporal signal reconstruction performance achieved by the analytical and deep learning methods across different frame repetitions ($M \in \{2,4,8\}$) under two FG-hv parameter combinations using Scheme 1 (grouping traces across repeated acquisitions). The red trace overlaid on the Res U-Net ($M = 8$) result highlights the temporal alignment of the reconstructed signal envelope with the injected sinusoidal source waveform. FG is for function generator voltage in Vpp, and hv is for ultrasound driving voltage in V. (b) Generalization test on a shallow-focus sample (focal depth = 27.5 mm), comparing the reconstructed 2D spatial maps obtained via simple averaging and the U-Net model. (c) Generalization test using Cascaded Dual-polarity Wave (CDW) coded excitation, showing reconstruction performance of Simple Averaging, Res U-Net, and the 1D Wiener Filter under two processing strategies: (1) decode before denoising and (2) denoise before decoding. (d) Validation using realistic physiological brainwave recordings. The reconstructed temporal profiles obtained by Simple Averaging and the U-Net model are compared with the original injected human electroencephalogram (EEG) waveform (containing an interictal spike, shown in red).

# Tables

**Table 1 Dataset preparation for spatial and temporal acquisition modes of acoustoelectric signals**

| | Spatial Acquisition | Temporal Scheme 1 | Temporal Scheme 2 |
| --- | --- | --- | --- |
| Recorded data per specimen and voltage pair | 2,048 frames × 64 scanlines × 128 fast-time samples | 8 acquisitions × 12,800 firings × 128 fast-time samples | |
| How one $M * 128$ input is formed | Stack the same scanline across $M$ consecutive frames | Stack traces at the same firing index across $M$ repeated acquisitions | Stack $M$ neighboring firings within one acquisition |
| Group size $M$ | 2, 4, 8, or 16 | 2, 4, or 8 | |
| Reference | Same specimen and scanline, averaged over 2,048 frames at $V_{FG} = 7\text{ V}$ and $V_{hv} = 50\text{ V}$ | Known injected waveform for modified normalized cross-correlation (mNCC) evaluation | |
| Role in the study | Training, validation, and performance evaluation in spatial reconstruction | Performance evaluation in temporal profile reconstruction | |

**Table 2 Statistical distribution parameters of system noise across various operating configurations**

| FG (Vpp) | hv (V) | Focus (mm) | $\mu$ | $\sigma$ | Skewness | Excess Kurtosis |
| --- | --- | --- | --- | --- | --- | --- |
| 0 | 0 | 37.5 | 0.000364 | 70.932 | -0.0001 | 0.0054 |
| 0 | 50 | 37.5 | -0.000435 | 70.727 | 0.0004 | 0.0056 |
| 1 | 10 | 37.5 | 0.000993 | 70.938 | 0.0004 | 0.0067 |
| 5 | 30 | 37.5 | 0.000971 | 70.936 | 0.0001 | 0.0061 |
| 7 | 0 | 37.5 | -0.001000 | 70.849 | -0.0006 | 0.0062 |
| 7 | 50 | 37.5 | 0.000652 | 72.015 | -0.0001 | 0.0069 |
| 7 | 50 | 27.5 | 0.000113 | 70.851 | -0.0002 | 0.0067 |

$\mu$ and $\sigma$ are the mean and standard deviation of the digitized noise amplitude in ADC counts, respectively. Skewness and excess kurtosis are dimensionless and equal zero for a theoretical Gaussian distribution; excess kurtosis is kurtosis minus 3.

**Table 3 Quantitative Comparison of Analytical Baselines and Deep Learning Denoising in the Spatial Acquisition Mode. Note that Rep denotes number of frame repetitions ($M$).**

| M | | Averaging | Inverse | Wiener | SVD | 1D WF | 2D WF | DNN | 1D CNN | U-Net | Res U-Net | ViT |
| --- | --- | --- | --- | --- | --- | --- | --- | --- | --- | --- | --- | --- |
| **2** | **SNR** | 12.67 | 13.75 | 13.74 | 20.69 | 21.85 | 23.63 | 31.21 | 31.37 | 37.45 | **39.15** | 36.27 |
| | **MSE** | 0.739 | 0.313 | 0.316 | 0.317 | 0.316 | 0.289 | 0.276 | 0.266 | **0.265** | 0.266 | 0.278 |
| | **PSNR** | 27.04 | 30.85 | 30.79 | 30.83 | 31.12 | 31.53 | 31.91 | 32.24 | **32.27** | 32.21 | 32.04 |
| | **SSIM** | 0.382 | 0.844 | 0.872 | 0.838 | 0.817 | 0.880 | 0.901 | 0.901 | 0.902 | **0.903** | 0.901 |
| **4** | **SNR** | 13.81 | 15.14 | 15.13 | 20.14 | 24.29 | 26.53 | 35.58 | 33.66 | 38.47 | 37.99 | **42.67** |
| | **MSE** | 0.497 | 0.297 | 0.311 | 0.298 | 0.293 | 0.280 | 0.259 | 0.250 | **0.245** | 0.248 | 0.260 |
| | **PSNR** | 28.89 | 31.24 | 30.91 | 31.18 | 31.48 | 31.74 | 32.38 | 32.79 | **33.00** | 32.90 | 32.55 |
| | **SSIM** | 0.533 | 0.844 | 0.887 | 0.848 | 0.856 | 0.891 | 0.904 | 0.905 | **0.907** | 0.907 | 0.905 |
| **8** | **SNR** | 15.25 | 16.76 | 16.77 | 23.40 | 26.78 | 29.80 | 37.14 | 36.64 | 38.62 | **43.53** | 39.48 |
| | **MSE** | 0.373 | 0.280 | 0.309 | 0.283 | 0.280 | 0.274 | 0.244 | 0.229 | 0.234 | **0.225** | 0.247 |
| | **PSNR** | 30.33 | 31.71 | 30.96 | 31.53 | 31.69 | 31.88 | 32.86 | 33.42 | 33.45 | **33.53** | 33.05 |
| | **SSIM** | 0.676 | 0.842 | 0.895 | 0.865 | 0.878 | 0.897 | 0.908 | 0.909 | 0.911 | **0.911** | 0.909 |
| **16** | **SNR** | 16.84 | 18.52 | 18.58 | 22.99 | 29.42 | 33.23 | 43.72 | 38.64 | 39.14 | **47.98** | 39.88 |
| | **MSE** | 0.315 | 0.263 | 0.307 | 0.271 | 0.273 | 0.269 | 0.219 | 0.209 | 0.213 | **0.203** | 0.239 |
| | **PSNR** | 31.29 | 32.25 | 31.01 | 31.83 | 31.82 | 31.97 | 33.45 | 34.00 | 34.15 | **34.32** | 33.51 |
| | **SSIM** | 0.777 | 0.844 | 0.899 | 0.878 | 0.890 | 0.900 | 0.912 | 0.914 | 0.915 | **0.916** | 0.913 |
| **Mean** | **SNR** | 14.64 | 16.04 | 16.05 | 21.80 | 25.58 | 28.30 | 36.92 | 35.08 | 38.42 | **42.16** | 39.58 |
| | **MSE** | 0.481 | 0.288 | 0.311 | 0.292 | 0.291 | 0.278 | 0.250 | 0.239 | 0.239 | **0.235** | 0.256 |
| | **PSNR** | 29.39 | 31.51 | 30.92 | 31.34 | 31.53 | 31.78 | 32.65 | 33.11 | 33.22 | **33.24** | 32.79 |
| | **SSIM** | 0.592 | 0.843 | 0.888 | 0.857 | 0.860 | 0.892 | 0.907 | 0.908 | 0.909 | **0.909** | 0.907 |

M is the number of frame repetitions. Mean summarizes M = 2, 4, 8 and 16. SNR and PSNR are in dB. Higher SNR, PSNR and SSIM, and lower MSE, indicate better performance. Bold identifies the best result before display rounding.

**Table 4 Quantitative temporal-acquisition denoising performance measured by modified normalized cross-correlation (mNCC)**

| **Scheme 1: between acquisitions** | | | | | | **Scheme 2: within an acquisition** | | | | | |
|---|---|---|---|---|---|---|---|---|---|---|---|
| **Rank** | **Method** | **M = 2** | **M = 4** | **M = 8** | **Mean** | **Rank** | **Method** | **M = 2** | **M = 4** | **M = 8** | **Mean** |
| 1 | U-Net | **0.0885** | **0.1362** | **0.2176** | **0.1474** | 1 | U-Net | **0.0888** | **0.1326** | **0.1967** | **0.1394** |
| 2 | Res U-Net | 0.0803 | 0.1274 | 0.2017 | 0.1365 | 2 | Res U-Net | 0.0806 | 0.1240 | 0.1829 | 0.1292 |
| 3 | Wiener | 0.0790 | 0.1271 | 0.1961 | 0.1341 | 3 | Wiener | 0.0761 | 0.1187 | 0.1740 | 0.1229 |
| 4 | Averaging | 0.0778 | 0.1254 | 0.1986 | 0.1339 | 4 | Averaging | 0.0754 | 0.1177 | 0.1729 | 0.1220 |
| 5 | 1D WF | 0.0780 | 0.1263 | 0.1914 | 0.1319 | 5 | ViT | 0.0761 | 0.1151 | 0.1744 | 0.1218 |
| 6 | ViT | 0.0768 | 0.1195 | 0.1892 | 0.1285 | 6 | 1D WF | 0.0762 | 0.1150 | 0.1656 | 0.1189 |
| 7 | Inverse | 0.0773 | 0.1220 | 0.1844 | 0.1279 | 7 | Inverse | 0.0747 | 0.1149 | 0.1647 | 0.1181 |
| 8 | 1D CNN | 0.0564 | 0.0960 | 0.1658 | 0.1061 | 8 | 1D CNN | 0.0583 | 0.0932 | 0.1480 | 0.0998 |
| 9 | SVD | 0.0654 | 0.0941 | 0.1564 | 0.1053 | 9 | SVD | 0.0615 | 0.0866 | 0.1380 | 0.0954 |
| 10 | DNN | 0.0378 | 0.0615 | 0.1278 | 0.0757 | 10 | DNN | 0.0355 | 0.0523 | 0.1052 | 0.0643 |

All numerical entries are mean mNCC scores (dimensionless; higher is better). Mean pools M = 2, 4 and 8. Rank orders methods by Mean within each scheme. Bold identifies the highest score in each numerical column.

**Table 5 Quantitative Comparison of Analytical Baselines and Deep Learning Denoising in the Generalization Test**

| **Specimen Number** | | **Averaging** | **Inverse** | **Wiener** | **SVD** | **1D WF** | **2D WF** | **DNN** | **1D CNN** | **U-Net** | **Res U-Net** | **ViT** |
|---|---|---|---|---|---|---|---|---|---|---|---|---|
| **21** | **SNR** | 15.21 | 15.74 | 15.75 | 12.78 | 27.73 | 32.92 | 12.51 | 20.80 | **36.64** | 34.50 | 31.67 |
| | **MSE** | 0.524 | 0.348 | 0.380 | 0.423 | 0.345 | 0.333 | 0.416 | 0.367 | **0.300** | 0.307 | 0.319 |
| | **PSNR** | 28.93 | 30.51 | 29.84 | 29.30 | 30.62 | 30.81 | 29.38 | 30.25 | **32.31** | 32.15 | 31.65 |
| | **SSIM** | 0.602 | 0.856 | 0.904 | 0.845 | 0.876 | 0.907 | 0.908 | 0.910 | 0.920 | **0.921** | 0.920 |
| **22a**[*] | **SNR** | 13.66 | 13.85 | 13.83 | 12.72 | 21.41 | 22.37 | 9.32 | 15.30 | 21.25 | **24.54** | 20.76 |
| | **MSE** | 0.476 | 0.321 | 0.338 | 0.356 | 0.313 | **0.302** | 0.358 | 0.418 | 0.401 | 0.374 | 0.352 |
| | **PSNR** | 27.94 | 29.19 | 28.90 | 28.67 | 29.40 | **29.56** | 28.62 | 28.10 | 28.37 | 28.50 | 28.71 |
| | **SSIM** | 0.523 | 0.799 | **0.823** | 0.777 | 0.785 | 0.820 | 0.812 | 0.797 | 0.797 | 0.804 | 0.816 |
| **22b**[*] | **SNR** | 13.97 | 14.29 | 14.26 | 8.97 | **16.77** | 16.09 | 4.91 | 9.31 | 13.30 | 13.82 | 11.12 |
| | **MSE** | 2.824 | 0.829 | **0.343** | 0.741 | 0.947 | 0.716 | 0.570 | 1.682 | 3.662 | 2.729 | 2.802 |
| | **PSNR** | 20.58 | 26.96 | **28.83** | 26.23 | 25.94 | 27.44 | 27.24 | 25.24 | 24.45 | 23.99 | 25.08 |
| | **SSIM** | 0.172 | 0.641 | **0.801** | 0.550 | 0.583 | 0.735 | 0.743 | 0.689 | 0.648 | 0.635 | 0.727 |
| **23** | **1**[**] | 0.0475 | 0.0399 | 0.0455 | 0.0421 | 0.0571 | NA | 0.0404 | 0.0396 | **0.0661** | 0.0594 | 0.0468 |
| | **2**[**] | 0.0433 | 0.0359 | 0.0413 | 0.0403 | 0.0561 | NA | 0.0390 | 0.0471 | **0.0690** | 0.0636 | 0.0536 |

*: 22a: Decode before denoising; 22b: Denoise before decoding;

**: For Specimen 23, 1, Scheme 1 $mNCC$; 2, Scheme 2 $mNCC$. NA means not applicable: 2D WF was not applied to temporal-acquisition data. SNR and PSNR are in dB. Higher SNR, PSNR, SSIM and mNCC, and lower MSE, indicate better performance. Bold identifies the best result before display rounding.